\documentclass{aa}  

\usepackage{graphicx}
\usepackage{txfonts}
\usepackage{lipsum}
\usepackage{adjustbox}
\usepackage{booktabs}
\usepackage{subcaption}         
\usepackage{lscape}             
\usepackage{placeins}           

\providecommand{\gaia}{\textit{Gaia}}

\begin{document}

   \title{Gaia Data Release 4}
   \subtitle{Search for binaries with compact companions through large-amplitude ellipsoidal modulation}
   \titlerunning{Gaia DR4. Search for binaries with compact companions through large-amplitude ellipsoidal modulation}

%
%
%

   \author{M.~Pawlak\inst{1}\corrauth{michal.pawlak@fysik.lu.se}        
        \and T.~Mazeh\inst{2}
        \and M.~Ratajczak\inst{3}
        \and {\L}.~Wyrzykowski\inst{3,4}
        \and M.~Wicker\inst{3}
        \and G.~Jevardat de Fombelle\inst{5}
        \and M.~Audard\inst{6}
        \and C.~Chaudet\inst{5}
        \and N.~Chornay\inst{5}
        \and B.~Holl\inst{5, 6}
        \and N.~Mowlavi\inst{6}
        \and K.~Nienartowicz\inst{6,7}
        \and L.~Rimoldini\inst{5}
        \and P.~García-Lario\inst{8}
        \and P.~Gavras\inst{9}
        \and D.~W.~Evans\inst{10}
        \and M.~Riello\inst{10}
        \and L.~Eyer\inst{5} 
        }

   \institute{Lund Observatory, Division of Astrophysics, Department of Physics, Lund University, Box 43, SE-221 00, Lund, Sweden
    \and
    School of Physics and Astronomy, Tel Aviv University, Tel Aviv, 6997801, Israel
    \and
    Astronomical Observatory, University of Warsaw, Al. Ujazdowskie 4, 00-478 Warszawa, Poland
    \and
    Astrophysics Division, National Centre for Nuclear Research, Pasteura 7, 02-093, Warsaw, Poland
    \and
    Department of Astronomy, University of Geneva, Ch. d’Ecogia 16, 1290 Versoix, Switzerland
    \and
    Department of Astronomy, University of Geneva, Chemin Pegasi 51, 1290 Versoix, Switzerland
    \and
    Sednai Sàrl, Rue des Marbriers 4, 1204 Genève, Switzerland
    \and
    European Space Agency (ESA), European Space Astronomy Centre (ESAC), Camino Bajo del Castillo s/n, Urb.\ Villafranca del Castillo, 28692 Villanueva de la Ca{\~n}ada, Spain 
    \and
    Starion for European Space Agency (ESA), Camino bajo del Castillo, s/n, Urbanización Villafranca del Castillo, Villanueva de la Ca{\~n}ada, 28692 Madrid, Spain
    \and
    Institute of Astronomy, University of Cambridge, Madingley Road, Cambridge CB3~0HA, United Kingdom}
    \authorrunning{Pawlak, M. et al.}

   \date{Received September 30, 20XX}

 
  \abstract
   {Dormant black holes and neutron stars in close binary systems can be identified through large-amplitude ellipsoidal variability of their luminous companions.}
   {The aim of this work is to provide a new sample of large-amplitude ellipsoidal binaries based on fourth \textit{Gaia} data release (DR4) that may host compact companions. } 
   {We use the methodology used in \textit{Gaia} DR3, selecting the candidates by the modified Minimum Mass Ratio (mMMR), a lower limit on the mass ratio of the system, derived from the amplitude of the ellipsoidal variability. Compared to DR3, we extend the period search range up to 50 days and apply an additional pre-selection criterion based on the period-luminosity relation for close binaries, to increase the purity of the sample.}
   {We provide a list of $6\,224$ high-amplitude ellipsoidal binaries with a mMMR $>0.5$, which is intended to be a starting point for radial-velocity follow-up of systems that might host compact companions. We also define two more restrictive subsets with mMMR $>1$ and with mMMR $>1$ within $3\sigma$ limit, resulting in $2\,603$ and 366 candidates, respectively. Cross match with \gaia{} spectroscopic binary catalog identifies three particularly interesting ellipsoidal candidates that might have compact companions.
}
   {}


   \maketitle

\nolinenumbers

\section{Introduction}

Black holes are the final product of massive star evolution. While the theoretical models  \citep[e.g.,][]{Breivik2017} predict about $10^6$ stellar-mass black holes in the Galaxy, of which fewer than 30 has been previously confirmed \citep{CorralSantana2016}. The majority of those black holes reside in close, interacting binaries, where mass transfer from the non-compact companion results in high-energy, X-ray emission---a characteristic feature of such systems allowing for their detection \citep{Remillard2006}.

However, the X-ray binaries likely constitute only a small fraction of the total population of black hole binaries. A much larger population remains undetected, since the orbital separation is too large for the components to interact. Until recently, only three such systems have been discovered, all of them using a \textit{Gaia} astrometric solution \citep{Elbadry2023a, Elbadry2023b, Gaia2024}. With 23 newly discovered systems, \textit{Gaia} Data Release 4 (DR4) has increased the number of high-confidence dormant black holes to 26 \citep{DR4-DPACP-225}.

Most of the known X-ray black hole binaries have short orbital periods below one day \citep{Tetarenko2016}. On the other hand, the astrometric method is most suited for detecting black holes on wide binary orbits of tens to hundreds of days. In this work, we focus on the systems that fall into the gap between those two populations, aiming to find systems that are too wide to be interacting but too close to show significant astrometric variability. Such systems can be detected by ellipsoidal modulation, a  photometric variability caused by tidal distortion of the visible component in the system \citep{Zucker2007,Faigler2011,Faigler2012}.

The first \textit{Gaia} catalog of $6\,306$ high-amplitude ellipsoidal candidates for black hole binaries has been published in \textit{Gaia} DR3 \citep{Gomel2023}. 
Ground-based follow-up observations were able to reject a few of their candidates \citep{Nagarajan2023,ODoherty2024}. 
This work builds on the methodology developed for DR3 and expands on it, delivering a new sample of ellipsoidal binaries with potential compact companions. We make the results publicly available as a part of \textit{Gaia} DR4 \citep{DR4-DPACP-297} in the {\tt vari\_compact\_companion} table, accessible via \textit{Gaia} data archive.\footnote{\url{https://gea.esac.esa.int/archive/}}

Photometric selection alone does not establish the component masses or the nature of the companion. Epoch radial velocities (RVs) provide an independent test of the binary interpretation and constrain the spectroscopic mass function. We therefore complement the photometric search with RVs studies from the Gaia Radial Velocity Spectrometer (RVS) instrument.

Section~2 describes the selection procedure and Section~3 presents the selected catalog. In Section~4, we analyze selected candidates using \gaia{} RVS data and discuss the results in Section.~5. 

\section{Method}

\begin{figure*}[htb]
    \centering
    \includegraphics[width=0.95\linewidth]{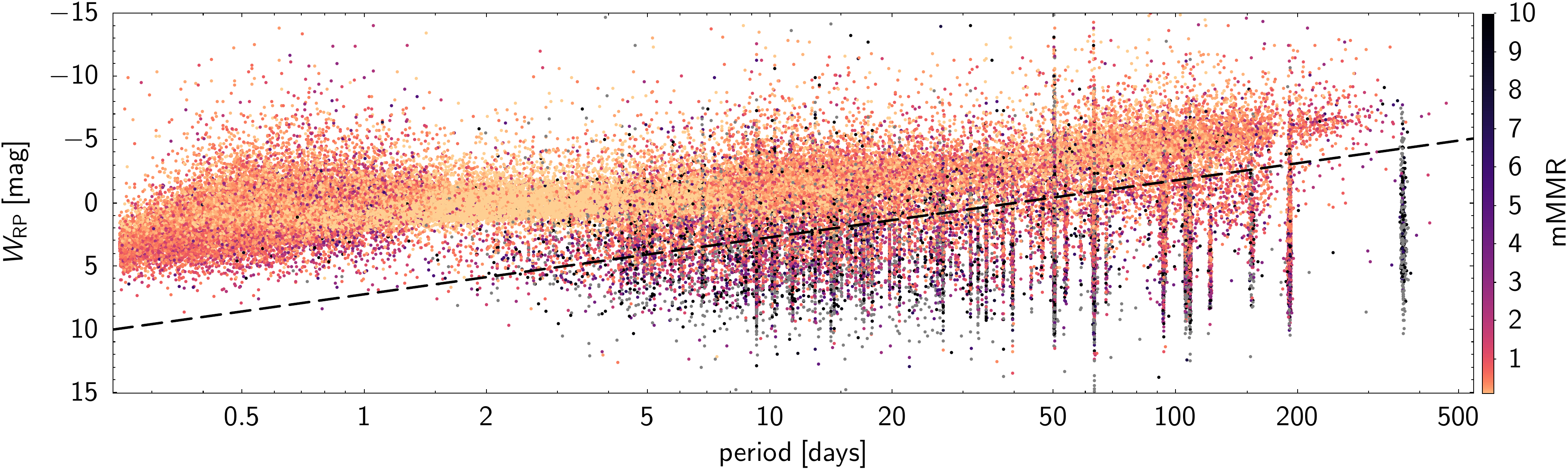}
    \includegraphics[width=0.95\linewidth]{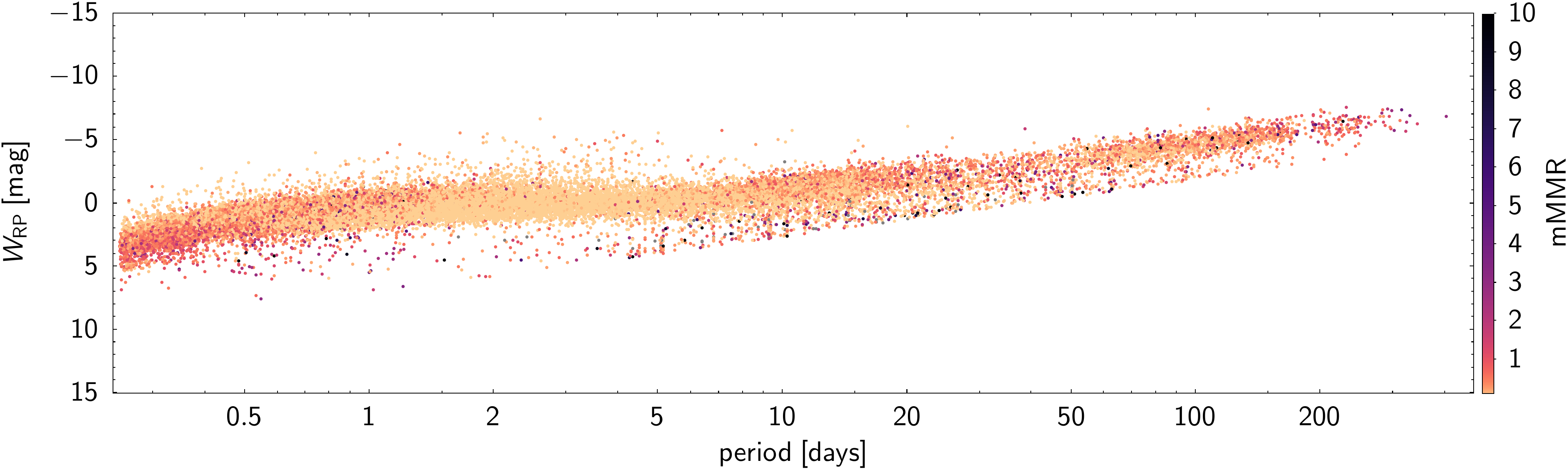}
    \caption{Period-luminosity diagram in $W_{\rm RP}$ reddening-free index. The vertical lines are period search artifacts, usually light curves with high photometric noise, resulting with fake high-amplitude second harmonic fit. The top panel shows the raw sample after the three-harmonic model step including $169\,009$ sources. The bottom panel shows the sample after $ \varpi/\varpi_{\rm error} > 5$ cut and period-luminosity cut defined as $W_{\rm RP} < -4.5logP +7.2$ (dashed line), resulting in a sample of $42\,614$ sources. }
    \label{fig:plr}
\end{figure*}

\begin{figure*}[htb]
    \centering
    \includegraphics[width=0.94
    \linewidth]{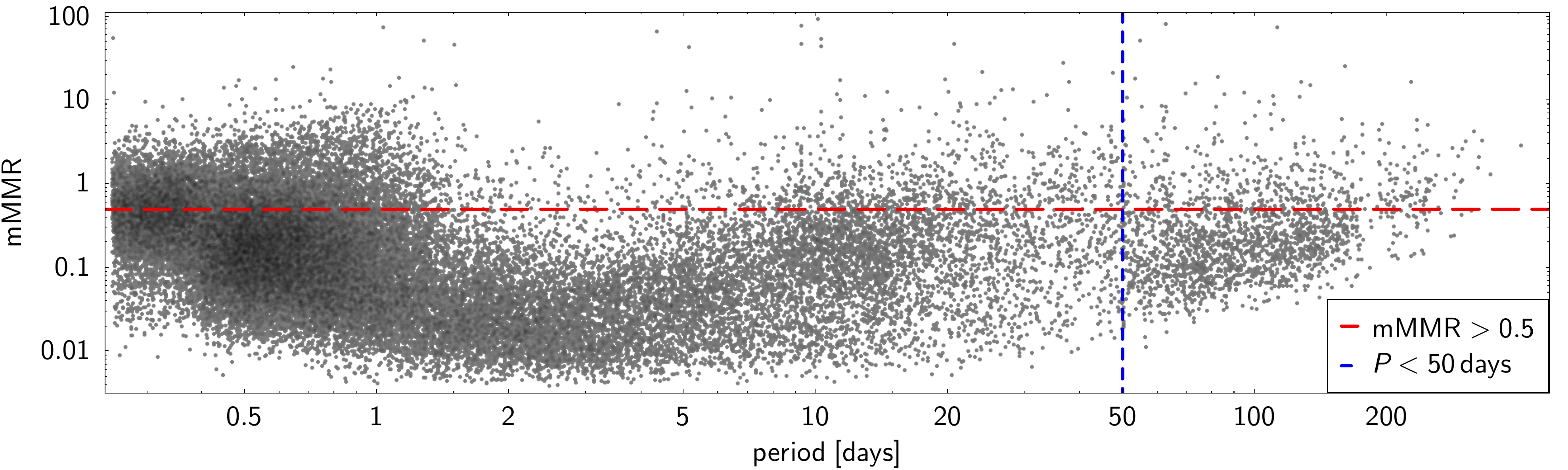}
    \caption{The selection of the base sample using mMMR and period. The mMMR $> 0.5 $ cut is marked with a horizontal red line and the $P<50$~days cut with the vertical blue line. The final selection of the Base sample is the top-left section of the plot, containing $6\,224$ systems.}
    \label{fig:qcut}
\end{figure*}

\subsection{Three-harmonic model}

We start by selecting the sources with membership probability greater than 50\% for an ellipsoidal (ELL) class returned by the \textit{Gaia} variability pipeline \citep{DR4-DPACP-255,DR4-DPACP-258}. We also include sources with probability greater than 50\% for contact binary (EW) class, due to potential risk of misclassifications between the two classes. This results in an input sample of about 4 million objects.

We use a methodology that is largely based on the one used in the previous data release \citep{Gomel2023}, with a few modifications. As a first step, we fit a three-harmonic model to each light curve with at least 25 points in the $G$ band:

\begin{equation}
G = A_0 + \ 
\sum_{i=1}^3 a_{i,\mathrm{c}} \cos\left[\frac{2 \pi i}{P} (t-T_0)\right] + \ 
a_{i,\mathrm{s}} \sin\left[\frac{2 \pi i}{P} (t-T_0)\right],
\label{eq:harmonics}
\end{equation}
with seven free parameters, $A_0, a_{i,\mathrm{c}}, a_{i,\mathrm{s}}$. $A_0$ reflects the mean magnitude of the light curve. We use the condition $a_{2,\mathrm{s}} = 0$, to derive $T_0$. The semi-amplitude of each harmonic is defined as:

\begin{equation}
A_i = \ 
\sqrt{a^2_{i,\mathrm{c}} + a^2_{i,\mathrm{s}}} \,\,\,\, 
\mbox{for~}i = 1, 2, 3\, .
\label{eq:semiAmp}
\end{equation}

We also derive three-harmonic models for time series in the $G_{\rm BP}$ and $G_{\rm RP}$ bands with at least 25 measurements (for fewer measurements, the model-related parameters are set to null or to an array of NaN).

Additional selection cuts based on semi-amplitudes in the $G$~band are performed on each system:

\begin{enumerate}
    \item $0.33 < A_2 / ({\rm max}(G) - {\rm min}(G)) < 0.6$,
    \item $A_2 / A_{\mathrm{2,error}} > 7$,
    \item $A_1 / A_{\mathrm{1,error}} > 3$ or $A_3 / A_{\mathrm{3,error}} > 3$,
	\item $A_1/A_2 < 1$ and $A_3/A_2 < 0.3$.
\end{enumerate}

The next stage is to identify high-amplitude ellipsoidal binaries. We do this by using equation~1 of \citet{Gomel2021b}, which estimates the ellipsoidal leading amplitude $A_2$ as a function of the fill-out factor $f$, the inclination $i$, and the mass ratio $q$: 

\begin{equation}
A_2 \approx
\frac{1}{\overline{L}/L_{_0}}\alpha_\mathrm{2} 
f^3 E^3(q) \ q \ \sin^2 i \ C(q,f) \, ,
\label{eq:qminEq}
\end{equation}
where 
$\overline{L}$ is the average luminosity of the star, $L_{_0}$ being the stellar brightness with no secondary at all, and
$E(q)$ is the \citet{Eggleton1983} approximation for the volume-averaged Roche-lobe radius in binary semi-major axis units.

The ellipsoidal coefficient $\alpha_2$ depends on the linear limb- and gravity-darkening coefficients of the primary and is expected to be in the $1$--$2$ range. 
The correction coefficient $C(q,f)$ starts at $1$ for $f = 0$ (no correction), as expected, and rises monotonically as $f\to 1$, obtaining a value of $\sim$$1.5$ at $f \gtrsim 0.9$ \citep{Gomel2021a}.

Assuming a fill-out factor $f = 0.95$, inclination of~$90^{\circ}$ and a typical $\alpha_2$ of~1.3 for the $G$-band \citep{Claret2019}, we solve for the modified minimum mass ratio (mMMR), $\hat{q}_{\rm min}$ \citep{Gomel2021b} for each ellipsoidal, within $10^{-9} < \hat{q}_{\rm min} < 100$, based on the observed second harmonic amplitude, $A_2$, in the $G$ band.

The uncertainty of $\hat{q}_{\rm min}$ is inherently large because of the uncertainty of $\alpha_2$, which we somewhat arbitrarily adopt to be $0.1$. Because the resulting distribution of $\hat{q}_{\rm min}$ is highly asymmetric, we compute the following quantity:

\begin{equation}
{\rm mMMR}_{\sigma} \equiv \hat{q}_{\rm min}-\sigma^{-}(\hat{q}_{\rm min}) \ ,
\end{equation}
to represent the $15.9$th percentile of its distribution,
where 
$\sigma^{-}(\hat{q}_{\rm min})$
is the negative-side $1\sigma$~uncertainty of $\hat{q}_{\rm min}$.

In the same manner,

\begin{equation}
{\rm mMMR}_{3\sigma} \equiv \hat{q}_{\rm min}-3\sigma^{-}(\hat{q}_{\rm min}) \ 
\end{equation}
represents the $0.135$th percentile of the $\hat{q}_{\rm min}$ distribution.

After running the initial sample through the three-harmonic model fitting, we end up with $169\,009$ light curves with a good fit.

\subsection{Period-luminosity relation}

Ellipsoidal binary systems are known to form period-luminosity (PL) relationships due to the correlation between the orbital period and the radius of the distorted component which, in close systems, is comparable to the semi-major axis of the orbit \citep[e.g.,][]{Rucinski1994,Wood1999,Pawlak2016,Jayasinghe2020}. We use this fact for the next filtering step.

Figure~\ref{fig:plr} shows the period-luminosity (PL) relation for all stars selected in the previous step plotted in the period--$W_{RP}$ plane, where $W_{RP}$ is the absolute \textit{Gaia} Wesenheit reddening-free index \citep{Lebzelter2019}, defined as:
\begin{equation}
    W_{RP} = G_{\rm RP} -1.3(G_{\rm BP}- G_{\rm RP}) + 5\log \varpi +5 \,,
\end{equation}
where $\varpi$ is the measured parallax in arcsec.

The main PL sequence is clearly visible; however a large number of outliers is also present. Those are mostly artifacts of the period search algorithm caused by the \textit{Gaia} scanning law and high photometric noise.

In order to remove this contamination, we introduce two additional cuts. First, we use a cut on the parallax relative error:
\begin{equation}
    \varpi/\varpi_{\rm error} > 5 \, .
\end{equation} 
While this cut serves mostly to select stars with reliable absolute magnitude, it also helps to filter out low-quality, noisy light curves, as illustrated in the lower panel of Fig.~\ref{fig:plr}. 

Second, we introduce a PL cut in order to remove the outliers remaining after the parallax cut:
\begin{equation}
    W_{RP} < -4.5{\rm log}P +7.2
\end{equation}

This step is illustrated in Fig.~\ref{fig:qcut} and results in a sample of $42\,614$ {\it bona fide} ellipsoidal binaries.

\subsection{mMMR and period cuts}

The final step of the selection process is selecting the candidates with high mMMR. For that purpose we adopt the same cut as in \citet{Gomel2023}:
\begin{equation}
    \hat{q}_{\rm min} > 0.5
\end{equation}
Additionally, we introduce a period cut of: 
\begin{equation}
    P < 50\; \rm days
\end{equation}
in order to remove the binaries with an obvious red giant primary from the sample. This step is illustrated in Fig.~\ref{fig:qcut}. 
Further information about data processing can be found in Gaia DR4 documentation \citep{documentationeDR4}.

\section{Catalog of ellipsoidal candidates}

The final list published as the {\tt vari\_compact\_companion} table includes $6\,224$ {\it bona fide} ellipsoidal binaries with mMMR greater than 0.5. While the number of objects is very close to the one published in \textit{Gaia} DR3 \citep{Gomel2023}, the sample is substantially different. 

The most important change is that we have significantly extended the orbital period range. Instead of 0.25 -- 2.5 days in DR3, we now have a range of 0.25 -- 50 days. While the majority of the candidates are still in the short-period range (P < 2.5 days), which typically corresponds to close, main-sequence binaries, we also include off-the-main-sequence stars with typical periods up to 10~days, all the way up to the red clump. However, we still choose to exclude obvious red giants ($P > 50$~days). While binaries with a red giant primary can obviously host a black hole, such a system would be very difficult to distinguish from a giant-dwarf system with no-compact companion, due to extreme difference in the luminosity between the two luminous components.

Another change compared to DR3 is an additional filtering step based on the period-luminosity relation, in order to decrease the contamination by both spurious period detections and other variability types that show light curve shape similar to ellipsoidal binaries.

\begin{figure}[htb]
    \centering
    \includegraphics[width=0.99\linewidth]{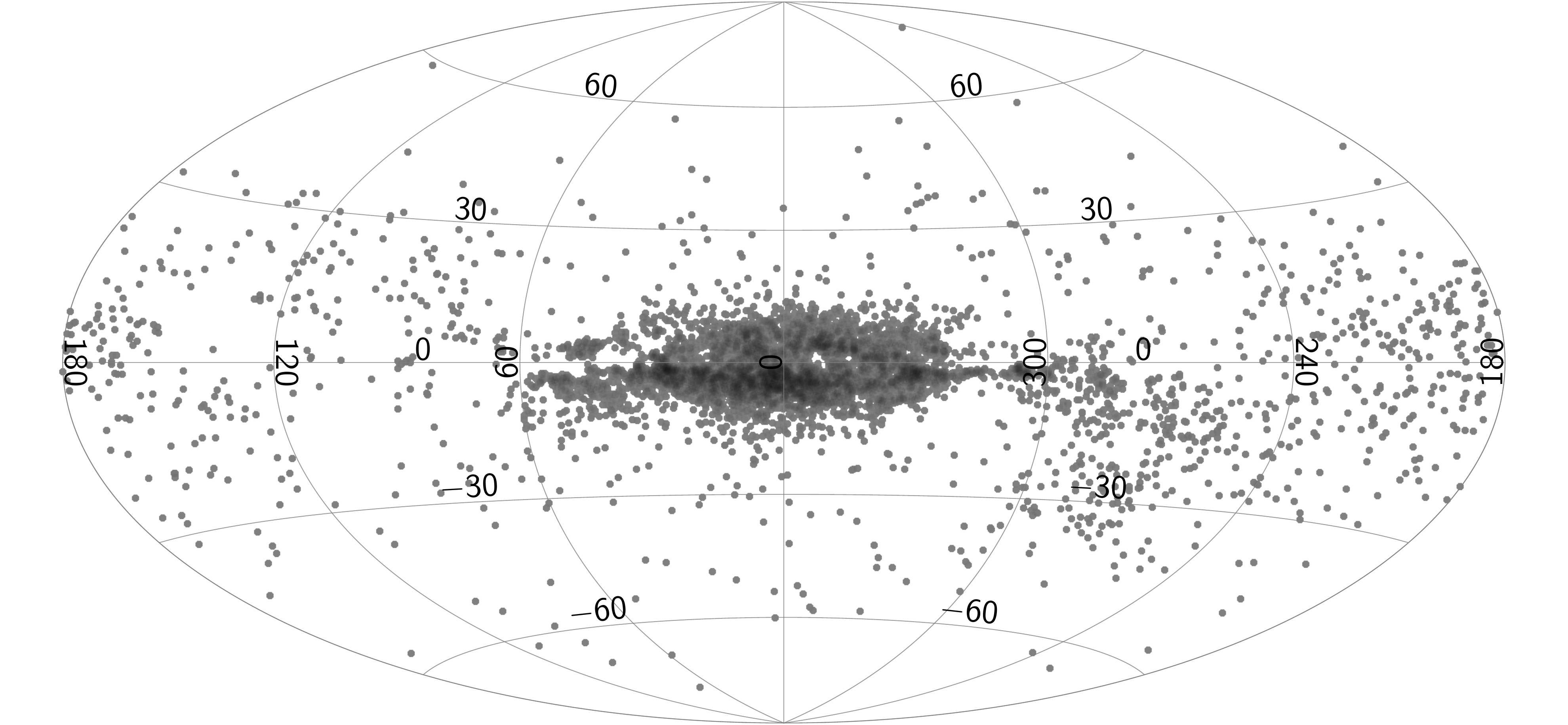}
    \caption{The distribution of the base sample, including $6\,224$ systems, on the sky in the Galactic projection.}
    \label{fig:sky}
\end{figure}

The on-sky distribution of the sample is presented in Fig.~\ref{fig:sky}. As expected, the majority of the systems concentrate in the dense sky regions around the Galactic Bulge, while a smaller fraction is distributed in the halo. 

\subsection{Gold and silver samples}

Out of the entire base sample, we define two subsamples of particularly interesting objects: the silver and the gold samples (Table~\ref{tab:samples}). 

The silver sample is composed of systems with best-fit mMMR greater than unity, i.e. systems where the less luminous or invisible companion is expected to be more massive than the primary (more luminous) component.

For the gold sample we use a more strict definition, requiring mMMR$_{3\sigma}$ (Eq.~5) to be greater than unity. In other words, we ask for the $3\sigma$ lower limit on the mMMR to be greater than unity. In this case, the less luminous or invisible companion should almost certainly be a compact object, provided the ellipsoidal model 
represents the system correctly, making those systems the most promising candidates.

\begin{figure*}
    \centering
    \includegraphics[width=0.49\linewidth]{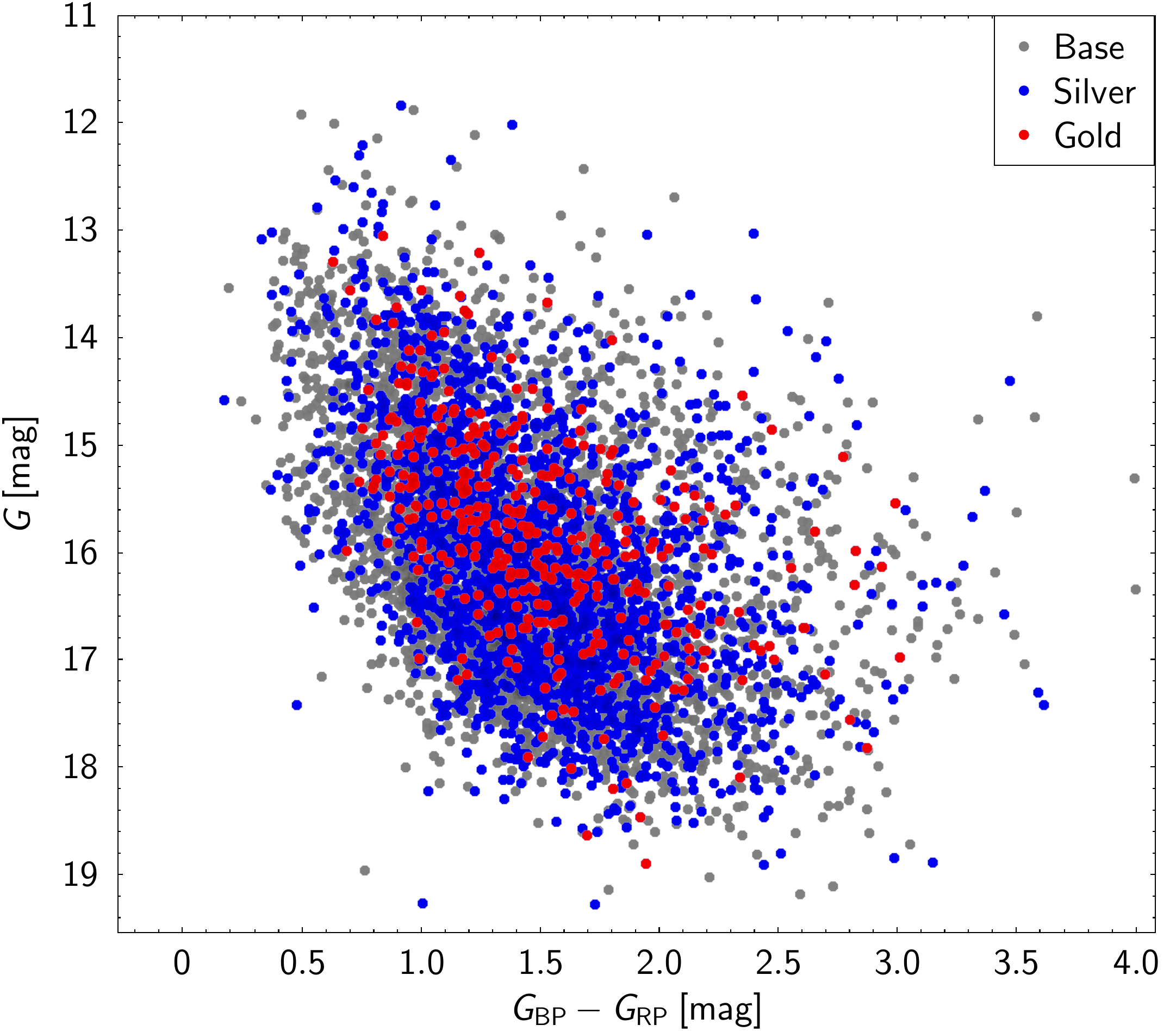}
    \includegraphics[width=0.49\linewidth]{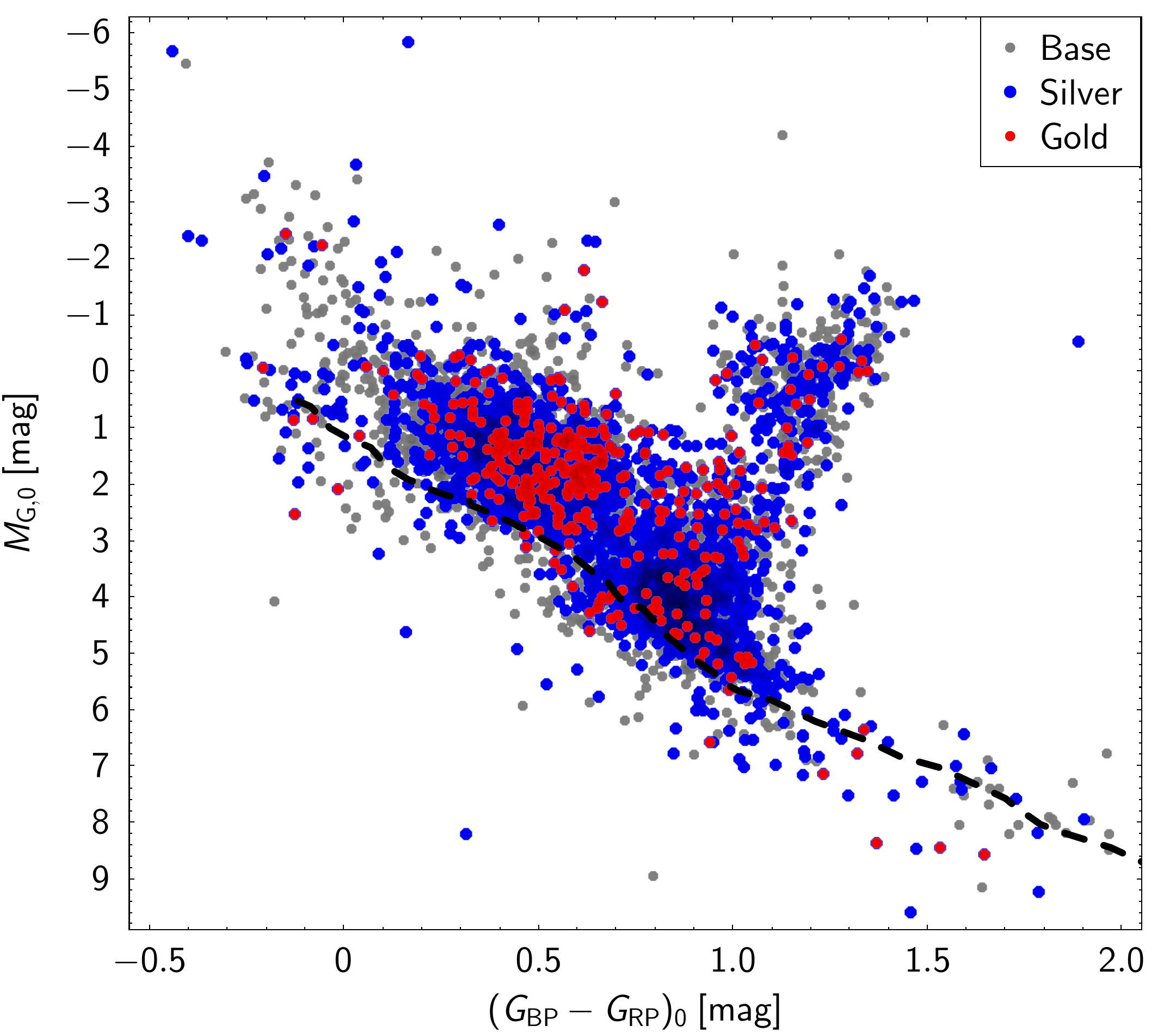}
    \caption{The Base (gray points), Silver (blue points), and Gold (red points) samples placed on the color-magnitude diagram, using observed (left panel) and parallax and reddening-corrected $G$-band magnitude (right panel). The theoretical mean main sequence based on \citep{Pecaut2013} is plotted with a dashed line for a reference.}
    \label{fig:cmd}
\end{figure*}

\begin{figure*}
    \centering
    \includegraphics[width=0.495\linewidth]
    {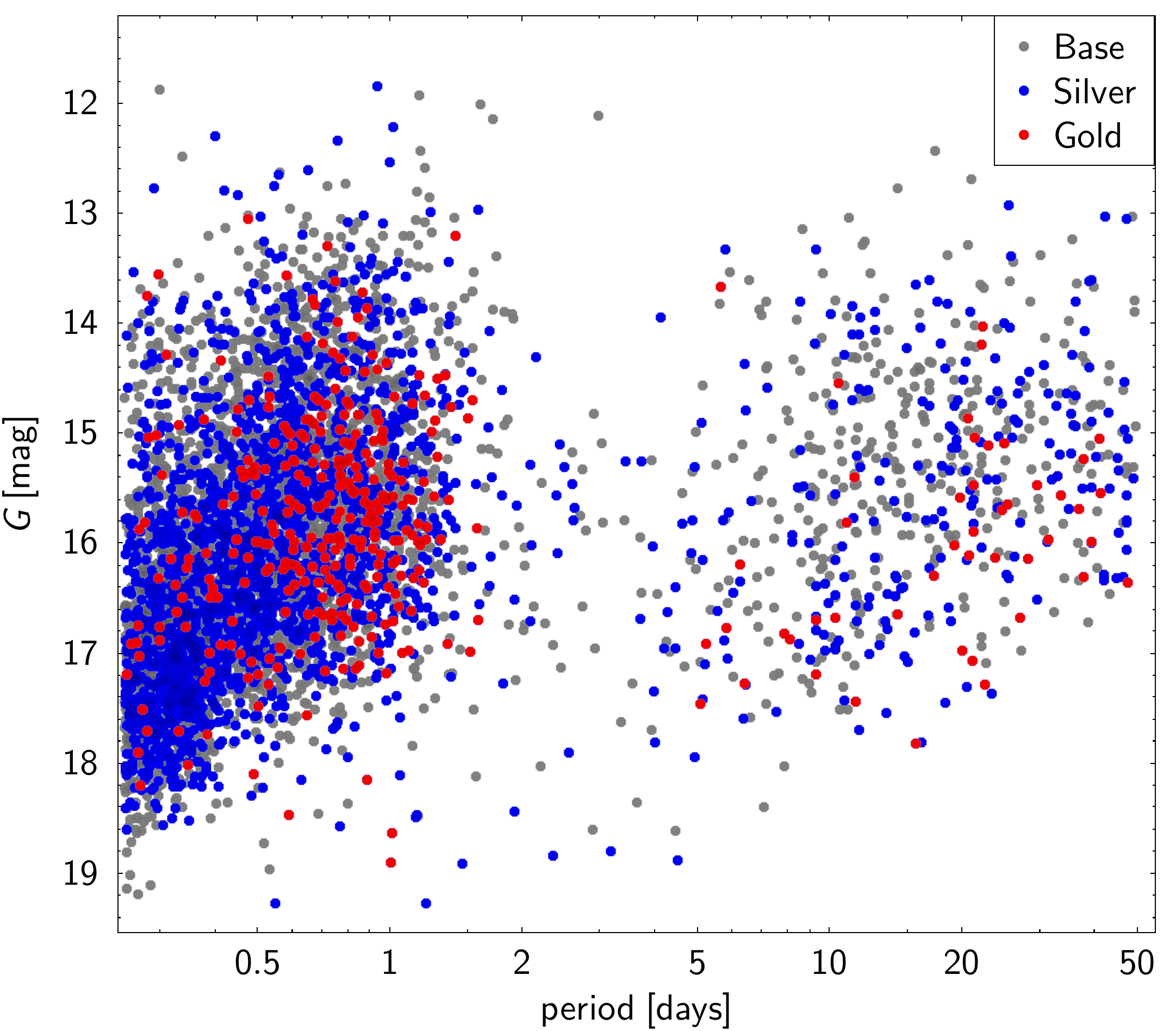}
    \includegraphics[width=0.495\linewidth]
    {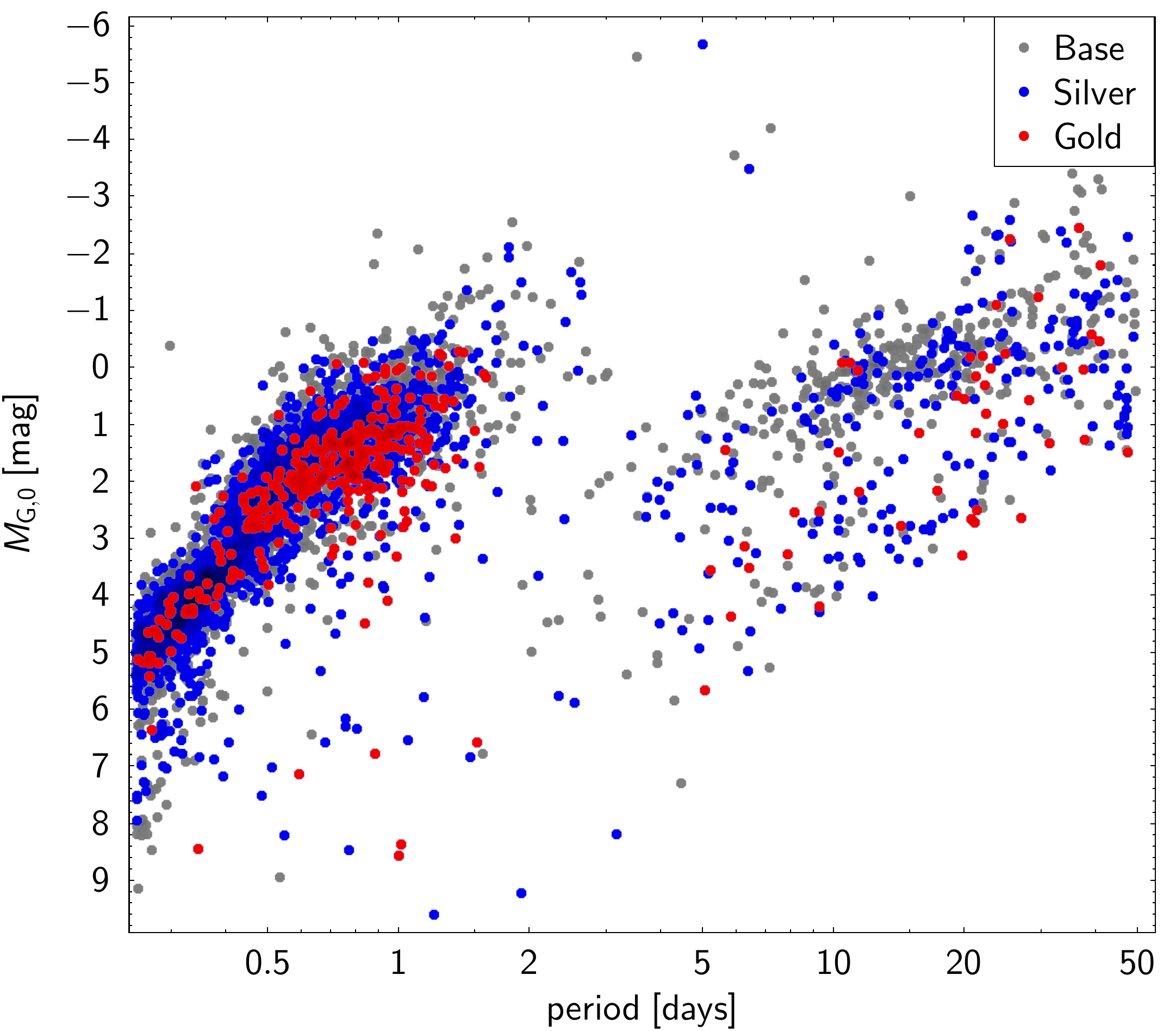}
    \caption{The distribution of the Base, Silver, and Gold samples in the period -- observed $G$-band magnitude (left panel) and parallax and reddening-corrected $M_G$ magnitude space (right panel). The color scheme is the same as in Fig.~\ref{fig:cmd}.}
    \label{fig:pl}
\end{figure*}

The distributions of each of the samples in the color-magnitude diagram are shown in Fig.~\ref{fig:cmd}. The majority of the systems are clearly located in the main sequence region, hence are likely binaries where the primary is a main sequence star. However, a number of systems off the main sequence all the way up to the red clump is also present. This is consistent with the 
period-luminosity distribution in Fig.~\ref{fig:pl}. The majority of the systems, in each of the categories are the main sequence stars with periods $P < 3$~days, similarly to the DR3 sample. The longer period range has not been explored in the previous data release. However, a discovery of an X-ray-quiet black hole binary with a period of about 10 days \citep{Shenar2022} makes this region particularly promising.

The entire sample is publicly available as a \textit{Gaia} DR4 data product {\tt vari\_compact\_companion}.  We list the exact database queries to extract each of the subsamples in Appendix A.

\begin{table}[]
    \centering
    \renewcommand{\arraystretch}{1.2}
        \caption{The summary of the candidate classes. The database queries to extract each of the samples are provided in the Appendix~A.}
    \begin{tabular}{l c c}
    \hline
         Class & Definition & \# of objects \\
         \hline
        Base   & -- & $6\,224$ \\
        Silver &  mMMR $>1$  & $2\,603$ \\
        Gold   &  mMMR$_{3\sigma}>1$ & 366\\
        \hline
    \end{tabular}
    \label{tab:samples}
\end{table}

\begin{figure}[t]
\centering
\includegraphics[width=\columnwidth]{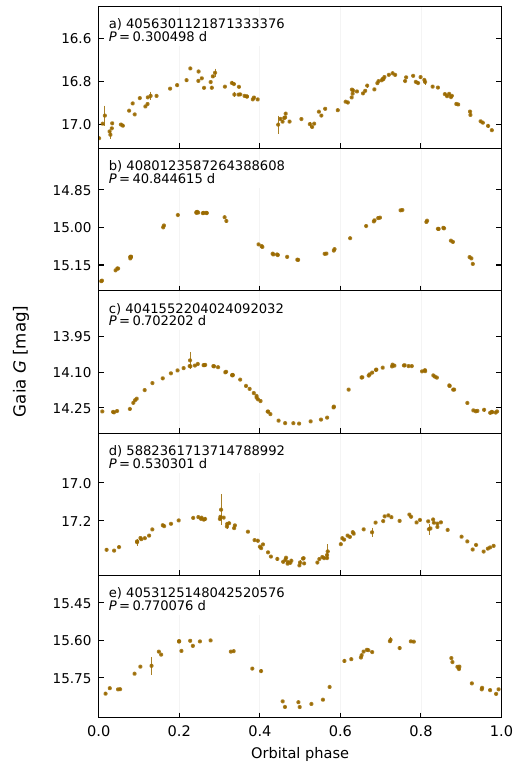}
\caption{Phase-folded Gaia $G$-band light curves of five gold sample examples spanning period and mean magnitude. Each panel is labeled with the source ID and orbital photometric period.}
\label{fig:gold_discussion_photometry}
\end{figure}

Figure~\ref{fig:gold_discussion_photometry} shows phase-folded Gaia $G$-band light curves of five gold-sample candidates, spanning a range of periods and mean magnitudes, together with the sources discussed in Section~\ref{sec:rvs}.

\section{Radial velocity studies of ellipsoidal candidates}
\label{sec:rvs}

Photometric selection identifies systems whose light curves are
consistent with ellipsoidal variability, but does not establish
their component masses or the nature of their companions. Epoch radial
velocities provide complementary constraints by estimating the spectroscopic mass function. 

\subsection{RV sample}

We cross-matched the full base sample of 6\,224 ellipsoidal candidates with the Non-Single-Star (NSS) catalog from Gaia DR4, identifying 28 single-lined systems: 25 \textit{SB1} solutions and 3 classified as \textit{EclipsingSpectroSB1 (ES)}. The latter three were retained in the sample, as visual inspection of their light curves revealed no clear evidence of eclipses.

\begin{figure}[t]
\centering
\includegraphics[width=0.5\textwidth]{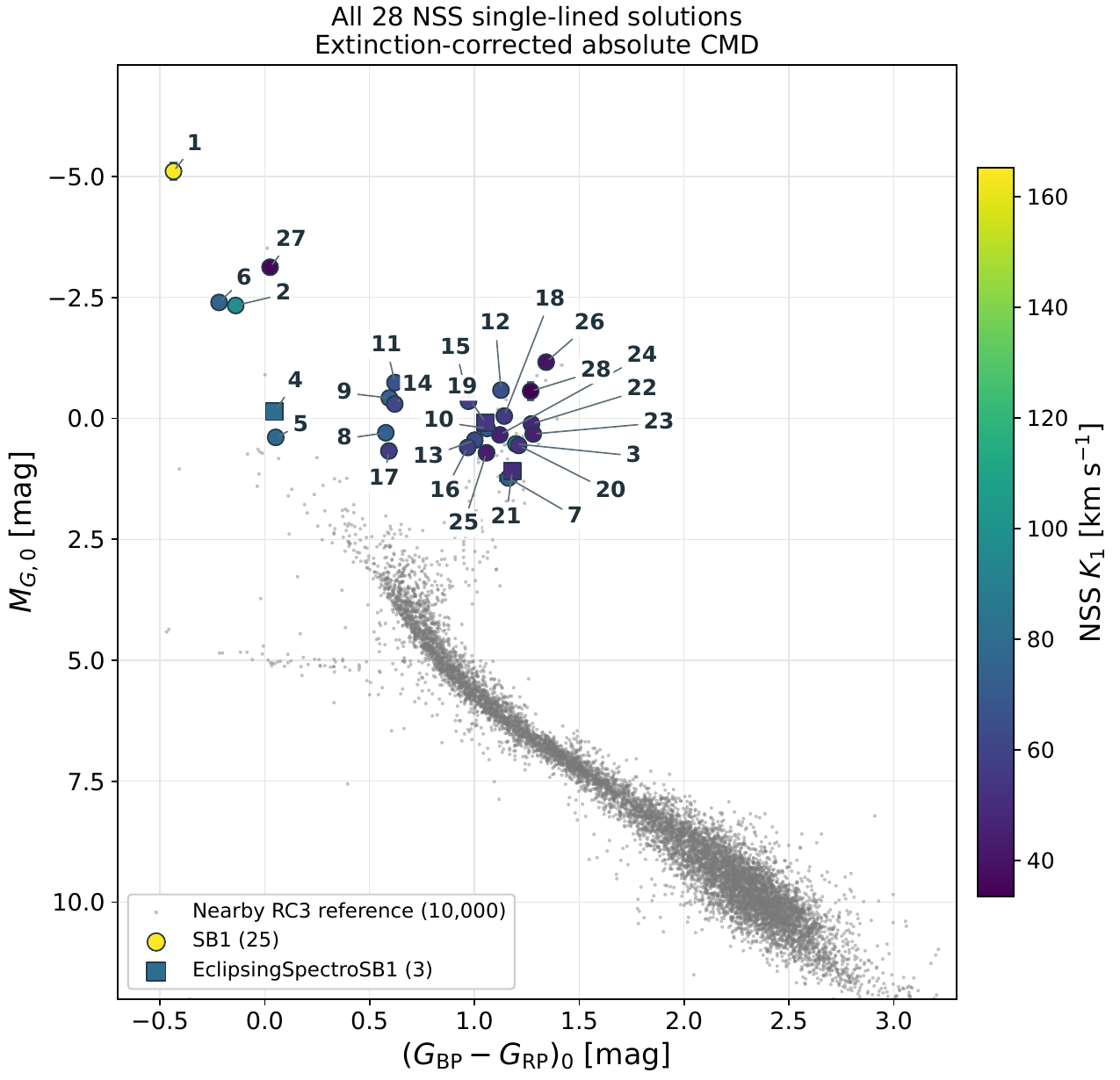}
\caption{Extinction corrected CMD of the RV selected 28 systems, with 10000 comparison stars within approximately 200~pc in grey. Colour coding indicates the value of $K_1$ from NSS solution, numbers match the row numbers in Table ~\ref{tab:nss28_summary}. }
\label{fig:nss28_cmd}
\end{figure}

Figure~\ref{fig:nss28_cmd} shows the selected 28 systems on an extinction-corrected color--magnitude diagram, with nearby comparison stars. The comparison sample includes up to 10\,000 objects selected by using the archive random index, with corrected parallax above 5~mas, parallax signal-to-noise above 20, $G<17$~mag, BP and RP flux signal-to-noise above 20, and non-negative extinction and reddening. Color coding indicates the value of $K_1$ from NSS solution, numbers match the row numbers in Table ~\ref{tab:nss28_summary}.

\subsection{Companion-mass constraints}

Table~\ref{tab:nss28_summary} summarizes orbital elements derived from the NSS solutions for all 28 selected systems, ordered by decreasing $K_1$. $P_{\rm NSS}$ denotes the orbital period from the NSS solution,$P_{\rm CC}$ represents the orbital period determined from the photometric compact-companion analysis (this work), and the $ES$ type designates the \textit{EclipsingSpectroSB1} solution flag. The mMMR value is taken from the photometric analysis (this work). Thirteen systems come from the silver sample, and another fifteen from the base sample. None of the gold-sample system has the NSS solution available. We note the discrepancies in the orbital period for systems no. 5 and 10. Visual inspection of light curves confirmed that photometric periods, 1.000294 and 21.567931~days, respectively, are the correct values for these systems.

Table~\ref{tab:nss28_mass_errors} presents the NSS ephemerides and remaining orbital parameters for these systems, along with the derived mass-function estimates. We adopted the GSP-Phot \citep{DR4-DPACP-265} primary mass estimate, with asymmetric errors from its 16th and 84th percentiles and calculated the minimum companion mass using the binary mass function. The resulting values are summarized in the table. $T_{\rm peri}$ is relative to J2017.5 TCB (JD 2457936.875). We calculated the minimum companion mass assuming an edge-on orientation ($i = 90^\circ$) when the inclination was unavailable; otherwise, the value from the NSS solution was used. For three \textit{ES} systems propagated errors are partial, conditional on the adopted $P$ and $e$, whose errors are unavailable.

\begin{table*}[t]
\begin{center}
\captionof{table}{NSS orbital solutions for all 28 selected candidates.}
\label{tab:nss28_summary}
\smallskip
\begin{adjustbox}{max width=0.99\linewidth}
\begin{tabular}{rlcrllllrl}
\toprule
No. & Gaia source ID & Type & $G$ [mag] & $P_{\rm NSS}$ [days] & $K_1$ [km\,s$^{-1}$] & $e$ & $\gamma$ [km\,s$^{-1}$] & mMMR & $P_{\rm CC}$ [days]  \\
\midrule
1 & \texttt{467267432222396544} & SB1 & 10.261 & $4.99291\pm0.00022$ & $165\pm12$ & $0.120\pm0.047$ & $-55.6\pm6.4$ & 1.118 & $4.992207$ \\
2 & \texttt{3401898906303342848} & SB1 & 12.402 & $35.6551\pm0.0063$ & $98.7\pm2.2$ & $0.071\pm0.023$ & $45.5\pm1.6$ & 0.953 & $35.646801$ \\
3 & \texttt{4262419694582401920} & SB1 & 13.805 & $17.4836\pm0.0027$ & $89.8\pm4.8$ & $0.158\pm0.056$ & $-1.7\pm2.9$ & 1.251 & $17.478005$ \\
4 & \texttt{4043340142973309696} & ES & 12.074 & $1.709382$ & $80.1\pm6.7$ & $0$ & $16.1\pm4.5$ & 0.716 & $1.709341$ \\
5 & \texttt{5943499920302083456} & SB1 & 13.976 & $0.4830994\pm0.0000058$ & $78.0\pm4.7$ & $0.189\pm0.055$ & $-4.0\pm3.6$ & 0.952 & $1.000294^{\dagger}$ \\
6 & \texttt{256444495724097024} & SB1 & 13.428 & $26.036\pm0.014$ & $74.4\pm3.2$ & $0.150\pm0.049$ & $-16.8\pm2.3$ & 0.622 & $26.020952$ \\
7 & \texttt{5933926408223667328} & SB1 & 13.871 & $5.6254\pm0.0014$ & $73.4\pm7.3$ & $0.40\pm0.10$ & $-38.8\pm3.4$ & 0.845 & $5.618815$ \\
8 & \texttt{4063551090837210624} & SB1 & 12.117 & $2.98224\pm0.00012$ & $73.1\pm2.5$ & $0.032\pm0.030$ & $9.3\pm1.7$ & 0.597 & $2.982318$ \\
9 & \texttt{6708608113131558912} & SB1 & 13.391 & $25.700\pm0.011$ & $73.1\pm4.3$ & $0.062\pm0.062$ & $-55.8\pm2.9$ & 1.077 & $25.704328$ \\
10 & \texttt{4168895063679990912} & SB1 & 14.585 & $4.19739\pm0.00032$ & $68.8\pm4.7$ & $0.224\pm0.057$ & $-58.4\pm3.6$ & 0.660 & $21.567931^{\dagger}$ \\
11 & \texttt{4124872198717934720} & SB1 & 13.613 & $38.871\pm0.016$ & $66.6\pm2.7$ & $0.075\pm0.033$ & $-9.6\pm1.5$ & 1.226 & $38.871181$ \\
12 & \texttt{4256559572479222528} & SB1 & 14.617 & $46.271\pm0.061$ & $65.3\pm6.4$ & $0.092\pm0.099$ & $1.2\pm4.9$ & 0.697 & $46.292397$ \\
13 & \texttt{5262470153293287040} & SB1 & 13.826 & $18.4828\pm0.0078$ & $62.7\pm3.0$ & $0.107\pm0.060$ & $72.1\pm3.2$ & 1.001 & $18.489760$ \\
14 & \texttt{6009567173143282816} & SB1 & 13.637 & $25.6946\pm0.0084$ & $60.8\pm3.4$ & $0.066\pm0.059$ & $47.1\pm2.0$ & 0.585 & $25.687772$ \\
15 & \texttt{353594628733465728} & SB1 & 13.625 & $39.401\pm0.014$ & $58.1\pm2.5$ & $0.017\pm0.039$ & $-22.5\pm1.6$ & 1.459 & $39.371620$ \\
16 & \texttt{4037408591340191744} & SB1 & 13.526 & $9.6391\pm0.0035$ & $56.8\pm3.2$ & $0.16\pm0.10$ & $-42.5\pm4.0$ & 0.894 & $9.636863$ \\
17 & \texttt{6761543516360490112} & SB1 & 13.602 & $6.55578\pm0.00083$ & $56.6\pm3.7$ & $0.102\pm0.066$ & $-22.4\pm2.5$ & 0.576 & $6.555568$ \\
18 & \texttt{6438289399868305664} & SB1 & 13.822 & $36.127\pm0.011$ & $55.2\pm2.0$ & $0.013\pm0.028$ & $14.7\pm1.2$ & 1.655 & $36.127546$ \\
19 & \texttt{6761776097414511488} & ES & 14.275 & $35.44767$ & $54.9\pm6.2$ & $0$ & $-134.9\pm4.7$ & 1.439 & $35.448937$ \\
20 & \texttt{5961332383994374272} & SB1 & 13.233 & $11.9951\pm0.0036$ & $52.9\pm3.6$ & $0.105\pm0.094$ & $0.9\pm2.3$ & 0.965 & $12.000974$ \\
21 & \texttt{1139072266598817664} & ES & 13.327 & $9.302153$ & $50.5\pm3.0$ & $0$ & $-20.7\pm2.4$ & 1.095 & $9.302158$ \\
22 & \texttt{4059525989337726976} & SB1 & 12.677 & $20.9011\pm0.0096$ & $47.6\pm1.3$ & $0.068\pm0.044$ & $-64.0\pm1.5$ & 0.651 & $20.892212$ \\
23 & \texttt{4050543769590243584} & SB1 & 12.440 & $17.3218\pm0.0068$ & $45.5\pm3.0$ & $0.156\pm0.078$ & $8.6\pm2.4$ & 0.895 & $17.323615$ \\
24 & \texttt{6749582238569128320} & SB1 & 13.880 & $12.6590\pm0.0041$ & $45.2\pm4.6$ & $0.12\pm0.12$ & $77.5\pm3.3$ & 1.297 & $12.649332$ \\
25 & \texttt{1743437043466728192} & SB1 & 13.032 & $11.0506\pm0.0026$ & $44.0\pm2.2$ & $0.127\pm0.057$ & $-40.1\pm2.0$ & 0.555 & $11.050020$ \\
26 & \texttt{4093626960110071680} & SB1 & 13.027 & $42.019\pm0.034$ & $39.8\pm1.5$ & $0.057\pm0.042$ & $-34.9\pm1.2$ & 1.087 & $42.081151$ \\
27 & \texttt{4630673798262390912} & SB1 & 10.452 & $42.7569\pm0.0065$ & $35.93\pm0.35$ & $0.052\pm0.012$ & $93.89\pm0.28$ & 1.542 & $42.754742$ \\
28 & \texttt{4077193423205901824} & SB1 & 13.799 & $28.577\pm0.024$ & $33.5\pm1.8$ & $0.062\pm0.049$ & $-35.0\pm1.3$ & 0.667 & $28.582438$ \\
\bottomrule
\end{tabular}
\end{adjustbox}
\end{center}
\end{table*}

\begin{table*}[h]
\centering
\caption{NSS orbital solutions for 28 systems and component-mass estimates.}
\label{tab:nss28_mass_errors}
\small
\setlength{\tabcolsep}{4pt}
\renewcommand{\arraystretch}{1.2}
\begin{adjustbox}{max width=\linewidth}
\begin{tabular}{rllllll}
\toprule
ID & $T_{\rm peri}$ [d] & $\omega$ [deg] & $i$ [deg] & $f(M)$ [$M_\odot$] & $M_1$ [$M_\odot$] & $M_2$ [$M_\odot$] \\
\midrule
1 & $2.17\pm0.34$ & $350\pm23$ & $\ldots$ & $2.28\pm0.50$ & $21.63^{+0.64}_{-0.77}$ & $\geq 14.34^{+1.46}_{-1.46}$ \\
2 & $-0.2\pm1.7$ & $175\pm18$ & $\ldots$ & $3.52\pm0.23$ & $4.733^{+0.032}_{-0.031}$ & $\geq 8.52^{+0.33}_{-0.33}$ \\
3 & $3.71\pm0.62$ & $52\pm15$ & $\ldots$ & $1.26\pm0.20$ & $1.147^{+0.101}_{-0.059}$ & $\geq 2.61^{+0.28}_{-0.27}$ \\
4 & $0.17984\pm0.00047$ & $0$ & $81.46\pm0.81$ & $0.091\pm0.023$ & $2.388^{+0.029}_{-0.029}$ & $1.03^{+0.11}_{-0.11}$ \\
5 & $-0.086\pm0.026$ & $3\pm20$ & $\ldots$ & $0.0225\pm0.0041$ & $2.629^{+0.015}_{-0.018}$ & $\geq 0.619^{+0.043}_{-0.043}$ \\
6 & $-5.1\pm1.2$ & $64\pm17$ & $\ldots$ & $1.07\pm0.14$ & $5.193^{+0.062}_{-0.045}$ & $\geq 4.73^{+0.30}_{-0.30}$ \\
7 & $1.77\pm0.24$ & $254\pm13$ & $\ldots$ & $0.178\pm0.059$ & $1.46^{+0.46}_{-0.26}$ & $\geq 1.03^{+0.24}_{-0.19}$ \\
8 & $0.49\pm0.70$ & $335\pm85$ & $\ldots$ & $0.121\pm0.012$ & $2.222^{+0.025}_{-0.039}$ & $\geq 1.100^{+0.049}_{-0.050}$ \\
9 & $-7.4\pm2.9$ & $10\pm40$ & $\ldots$ & $1.03\pm0.18$ & $2.622^{+0.020}_{-0.018}$ & $\geq 3.31^{+0.31}_{-0.31}$ \\
10 & $-0.88\pm0.15$ & $9\pm15$ & $\ldots$ & $0.131\pm0.028$ & $1.51^{+0.11}_{-0.11}$ & $\geq 0.919^{+0.094}_{-0.094}$ \\
11 & $-9.9\pm2.1$ & $157\pm19$ & $\ldots$ & $1.18\pm0.14$ & $2.814^{+0.022}_{-0.051}$ & $\geq 3.68^{+0.24}_{-0.24}$ \\
12 & $13.7\pm7.7$ & $241\pm58$ & $\ldots$ & $1.32\pm0.39$ & $1.496^{+0.062}_{-0.064}$ & $\geq 2.98^{+0.53}_{-0.53}$ \\
13 & $-6.6\pm1.7$ & $121\pm33$ & $\ldots$ & $0.463\pm0.068$ & $0.942^{+0.015}_{-0.025}$ & $\geq 1.34^{+0.11}_{-0.11}$ \\
14 & $-5.0\pm2.4$ & $291\pm34$ & $\ldots$ & $0.59\pm0.10$ & $2.467^{+0.017}_{-0.021}$ & $\geq 2.42^{+0.20}_{-0.20}$ \\
15 & $-19\pm16$ & $345\pm146$ & $\ldots$ & $0.80\pm0.10$ & $2.433^{+0.043}_{-0.041}$ & $\geq 2.80^{+0.19}_{-0.19}$ \\
16 & $3.56\pm0.67$ & $285\pm28$ & $\ldots$ & $0.175\pm0.031$ & $1.933^{+0.071}_{-0.106}$ & $\geq 1.198^{+0.098}_{-0.102}$ \\
17 & $2.32\pm0.66$ & $305\pm38$ & $\ldots$ & $0.121\pm0.024$ & $2.147^{+0.018}_{-0.016}$ & $\geq 1.082^{+0.093}_{-0.093}$ \\
18 & $-15\pm15$ & $63\pm147$ & $\ldots$ & $0.629\pm0.067$ & $1.079^{+0.081}_{-0.081}$ & $\geq 1.69^{+0.12}_{-0.12}$ \\
19 & $4.853\pm0.018$ & $0$ & $86.1\pm1.8$ & $0.61\pm0.21$ & $1.479^{+0.098}_{-0.084}$ & $1.92^{+0.35}_{-0.35})$ \\
20 & $-0.9\pm1.2$ & $303\pm38$ & $\ldots$ & $0.181\pm0.037$ & $1.33^{+0.33}_{-0.12}$ & $\geq 0.99^{+0.16}_{-0.11}$ \\
21 & $4.5781\pm0.0067$ & $0$ & $87.8\pm3.1$ & $0.124\pm0.022$ & $1.192^{+0.067}_{-0.051}$ & $0.787^{+0.069}_{-0.067}$ \\
22 & $-9.2\pm2.1$ & $193\pm35$ & $\ldots$ & $0.232\pm0.020$ & $1.171^{+0.071}_{-0.045}$ & $\geq 1.044^{+0.054}_{-0.047}$ \\
23 & $5.8\pm1.0$ & $12\pm24$ & $\ldots$ & $0.163\pm0.033$ & $1.438^{+0.071}_{-0.083}$ & $\geq 0.986^{+0.095}_{-0.097}$ \\
24 & $-1.3\pm1.6$ & $192\pm49$ & $\ldots$ & $0.118\pm0.037$ & $1.30^{+0.16}_{-0.10}$ & $\geq 0.81^{+0.12}_{-0.12}$ \\
25 & $1.77\pm0.95$ & $190\pm33$ & $\ldots$ & $0.095\pm0.014$ & $1.987^{+0.060}_{-0.049}$ & $\geq 0.931^{+0.061}_{-0.060}$ \\
26 & $13.6\pm4.2$ & $299\pm36$ & $\ldots$ & $0.274\pm0.032$ & $1.962^{+0.047}_{-0.024}$ & $\geq 1.480^{+0.083}_{-0.081}$ \\
27 & $-14.9\pm1.4$ & $24\pm11$ & $\ldots$ & $0.2047\pm0.0061$ & $4.554^{+0.060}_{-0.037}$ & $\geq 2.081^{+0.030}_{-0.028}$ \\
28 & $5.2\pm5.1$ & $248\pm63$ & $\ldots$ & $0.110\pm0.017$ & $1.24^{+0.20}_{-0.20}$ & $\geq 0.761^{+0.087}_{-0.086}$ \\
\bottomrule
\end{tabular}
\end{adjustbox}

\end{table*}

\begin{figure}
\centering
\includegraphics[width=0.95\columnwidth]{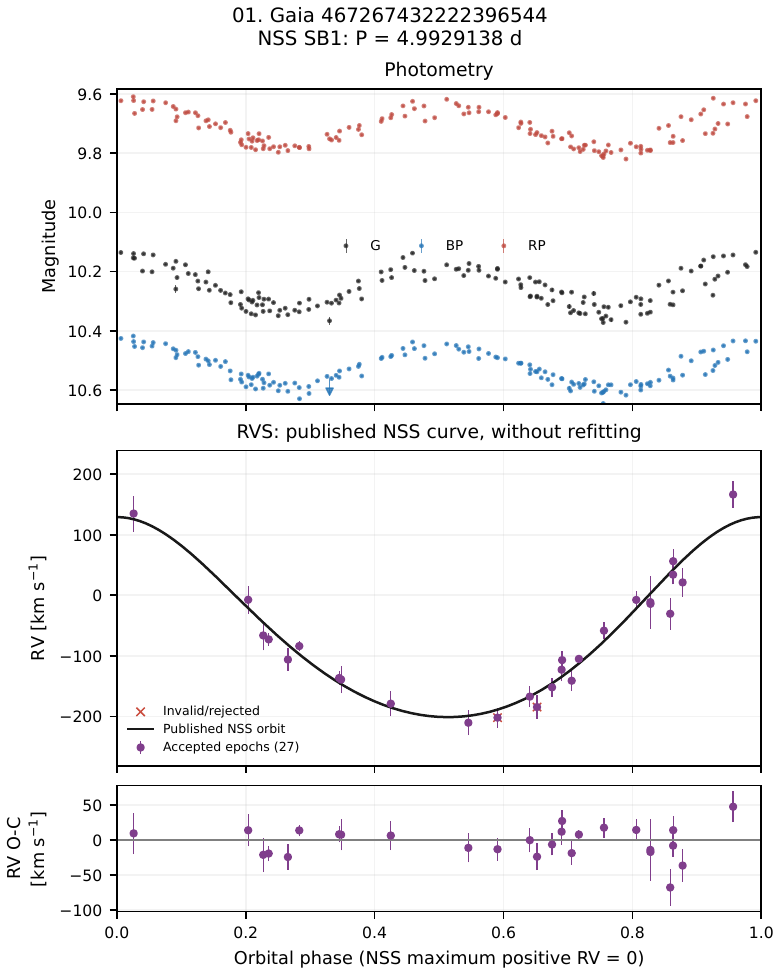}
\caption{Source no.~1 in the CMD and Table~\ref{tab:nss28_summary}: \textit{Gaia} 467267432222396544. From top to bottom: raw $G$, BP and RP magnitudes; epoch RVs with the NSS orbit; and RV residuals. Both data sets use the NSS period and a common phase zero at maximum positive NSS model RV. The slight misalignment in the light curve is due to the small offset of the NSS period from the photometic one.}
\label{fig:nss_source_1}
\end{figure}

\begin{figure}
\centering
\includegraphics[width=0.95\columnwidth]{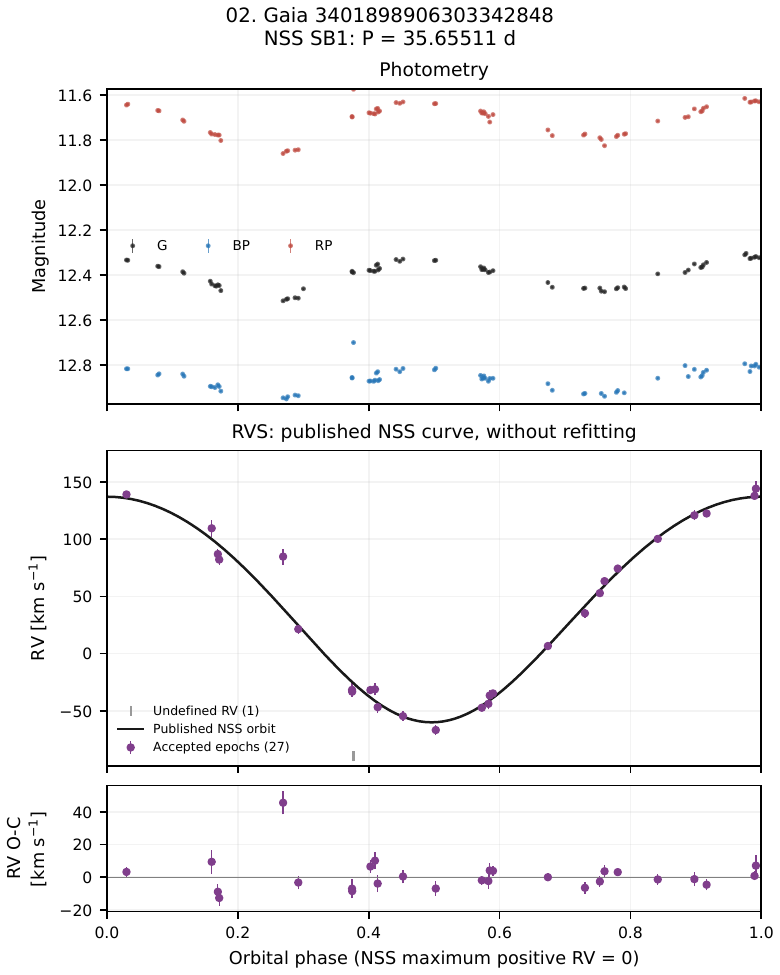}
\caption{Source no.~2 in the CMD and Table~\ref{tab:nss28_summary}: \textit{Gaia} 3401898906303342848. Symbols same as Fig.~\ref{fig:nss_source_1}}
\label{fig:nss_source_2}
\end{figure}

\begin{figure}
\centering
\includegraphics[width=0.95\columnwidth]{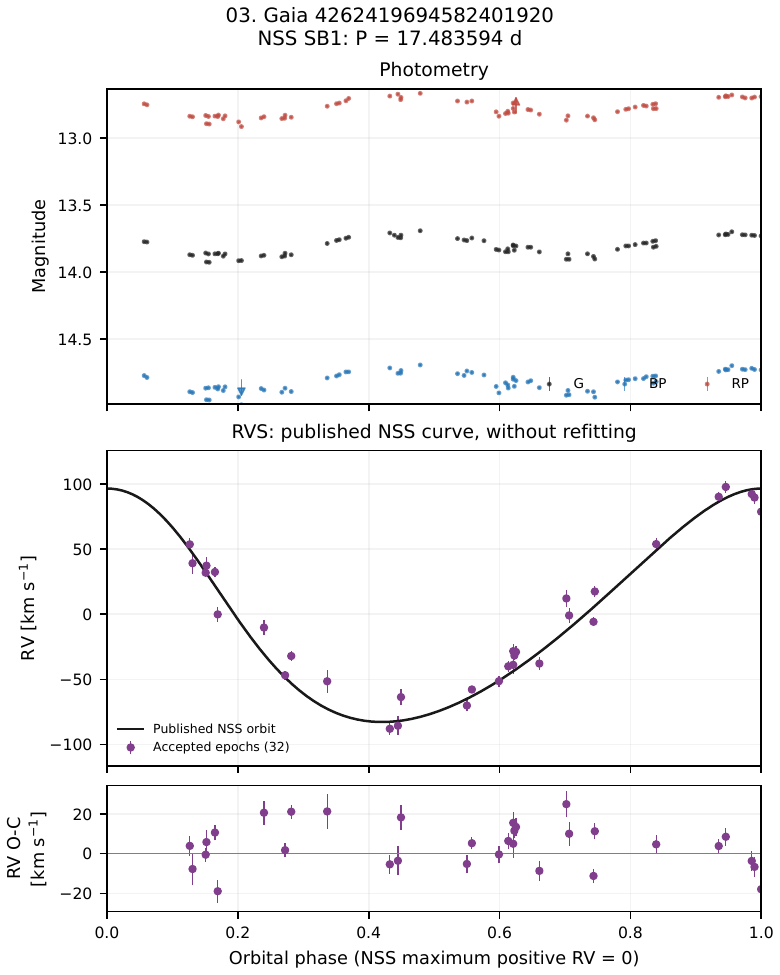}
\caption{Source no.~3 in the CMD and Table~\ref{tab:nss28_summary}: \textit{Gaia} 4262419694582401920. Symbols same as Fig.~\ref{fig:nss_source_1}}
\label{fig:nss_source_3}
\end{figure}

Figures~\ref{fig:nss_source_1}--\ref{fig:nss_source_3} present photometric and RV measurements for the three sources with the largest $K_1$, projected onto a common phase axis. From top to bottom, the panels show the $G$, $BP$, and $RP$ light curves, the RV measurements with the fitted NSS orbit, and the corresponding RV residuals. Arrows indicate off-scale values. Below, we describe the three cases with the highest $K_1$ values in detail.

\subsection{Gaia 467267432222396544, source no.~1}
\label{sec:source_467267432222396544}

For \textit{Gaia} 467267432222396544 (Fig.~\ref{fig:nss_source_1}), the NSS spectroscopic solution yields a mass function of $2.28\pm0.50 M_\odot$. Combined with the primary mass estimate of $M_1 = 21.63^{+0.64}_{-0.77} M_\odot$ from Gaia GSP-Phot, the inferred minimum secondary mass $M_{2,\mathrm{min}} = 14.3^{+1.46}_{-1.46} M_\odot$. While the secondary would nominally fall into the stellar-mass black hole regime, a compact object interpretation must be treated with extreme caution. An early B-type main-sequence companion ($M_2 \approx 14.3\,M_\odot$) would contribute $20\text{--}30\%$ of the optical flux; as demonstrated by \citet{Jayasinghe2023} and \citet{Shahaf2023}, unrecognized double-lined (SB2) line blending in SB1 procedures makes the fitted RV semi-amplitude $K_1$ higher, producing spuriously high mass functions. Additionally, GSP-Phot mass estimates for massive stars ($M_1 > 20\,M_\odot$) suffer from severe extinction degeneracies that can overestimate primary masses, making ordinary O+B binaries or Be star systems with disk emission far more probable explanations. High-resolution, multi-epoch spectroscopy oriented to searching for secondary absorption features is necessary before claiming a compact companion hypothesis.

\subsection{Gaia 3401898906303342848, source no.~2}
\label{sec:source_3401898906303342848}

For \textit{Gaia} 3401898906303342848 (Fig.~\ref{fig:nss_source_2}), the GSP-Phot primary mass of $M_1 = 4.733^{+0.032}_{-0.031} M_\odot$ implies a minimum companion mass of $M_{2,\mathrm{min}} = 8.52^{+0.33}_{-0.33} M_\odot$. The system is luminous ($M_{G,0} = -2.70$), consistent with a B-type primary. This source belongs to the high-mass-function SB1 candidate sample evaluated by \citet{Jayasinghe2023}. Because the spectroscopic minimum mass ratio is $q = M_2/M_1 \ge 1.8$, an unevolved main-sequence companion of $M_2 \approx 8.5\,M_\odot$ (B type) would be more massive, and more luminous, than the primary star. However, as with \textit{Gaia} 467267432222396544, as noted in evaluations of Gaia DR3 binary solutions \citep{Jayasinghe2023, Shahaf2023}, bright B-star SB1 candidates with $M_{2,\mathrm{min}} > M_1$ exhibit a high false-positive rate. These false positives come primarily from unrecognized SB2 line blending, sparse RV sampling, or post-mass-transfer configurations such as Algol-type systems with stripped donor stars. However, as $M_{2,\mathrm{min}} = 8.52\,M_\odot$ is within the stellar 
black-hole mass regime, this target represents a priority candidate for follow-up high-resolution and high-SNR spectroscopic observations. 

\subsection{Gaia 4262419694582401920, source no.~3}
\label{sec:source_4262419694582401920}

For \textit{Gaia} 4262419694582401920 (Fig.~\ref{fig:nss_source_3}), the NSS solution yields a binary mass function of $f(M) = 1.26\pm0.20\,M_\odot$. Combined with the GSP-Phot primary mass estimate of $M_1 = 1.147^{+0.101}_{-0.059}\,M_\odot$ (a G/F solar-type star), the inferred minimum secondary mass is $M_{2,\mathrm{min}} = 2.61^{+0.28}_{-0.27}\,M_\odot$, 

potentially representing an exceptionally massive neutron star. If the companion were a single main-sequence star ($M_2 \approx 2.6\,M_\odot$, A0V--A2V spectral type), its expected luminosity ($L_2 \sim 30\,\mathrm{L}_\odot$) would dwarf the solar-type primary ($L_1 \sim 1.5\,\mathrm{L}_\odot$) by more than an order of magnitude.

If high-resolution spectra confirm a single-lined G/F dwarf spectrum without underlying A-type continuum or broad Balmer absorption lines, a main-sequence secondary is ruled out. An alternative explanation includes an underestimated primary mass (if evolved). High-precision spectroscopic follow-up is required to validate the solution before establishing compact object nature.

\section{Discussion and Conclusions}

The catalog of high-amplitude ellipsoidal binaries presented in this work is meant as a starting point for future follow-up observations. It should be treated as a list of preliminary candidates for binaries with compact companions, rather than a list of confirmed or high-confidence black-hole binaries published in \citet{DR4-DPACP-225}.  

The main limiting factor of this approach is the fact that the sinusoid-like light curve shape
is not exclusive for binaries with compact companions. A very similar variability pattern can be produced by, e.g., high-inclination contact binaries \citep{Nagarajan2023,Kapusta2023}. While a recent theoretical study by \citet{Pesta2025} suggests that this degeneracy can be, to some extent, resolved
based on the light curve shape itself,  
a radial-velocity follow up is usually required to unambiguously identify a system as a black hole or neutron star binary.

The spectroscopic follow-up of the \textit{Gaia} DR3 sample \citep{Gomel2023} has not yet yielded a dormant black-hole discovery. The largest campaign so far \citep{Nagarajan2023} included observation of 14 targets that were determined to have a non-compact companion. Similarly, \citet{ODoherty2024} demonstrated that even mMMR significantly higher than unity does not guarantee a black hole companion. At the same time, systems with very small photometric amplitude, and therefore small mMMR, can still host a black hole, e.g. \citet{Shenar2022}.

\textit{Gaia} BH4 (\textit{Gaia} 6081751760764752640) is another example of a black-hole binary system with a very low-amplitude ellipsoidal modulation. The joint radial-velocity and astrometric analysis of \citet{DR4-DPACP-225} yields an orbital period of $P_{\rm orb}=1.877802\pm0.000012$~d and a black-hole mass of $8.76^{+1.29}_{-0.18}\,M_\odot$, with a roughly solar-mass visible companion. Despite its short orbital period, the source was classified as a solar-like variable rather than an ellipsoidal variable by the \textit{Gaia} variability pipeline. It is absent from our Base sample and therefore cannot be counted as a successful recovery by the present selection.

An independent analysis 
of \gaia{} BH4
reported in \citet{DR4-DPACP-225} identified a photometric period near $0.93894$~d, approximately half the orbital period, with a flux modulation of order one per cent. We recover this signal in all three \textit{Gaia} bands, with flux semi-amplitudes of the second orbital harmonic of approximately $0.81\%$, $0.91\%$, and $0.74\%$ in $G$, $G_{\rm BP}$, and
$G_{\rm RP}$, respectively. This double-wave modulation is consistent with ellipsoidal distortion, although the period
relationship alone does not uniquely establish the origin of the variability. 

\gaia{}   BH4 highlights the complementarity of low-amplitude photometry, large-amplitude radial velocities, and targeted astrometric modeling. Searches restricted to a particular variability class
can miss relevant systems. Conversely, a weak photometric signal can become informative once an independent orbital period is known. \gaia{} BH4 therefore motivates complementary RV-led searches and a reassessment of low-amplitude photometric variability in systems with compelling dynamical evidence for massive unseen companions.

For a broader photometric search, the full list of \textit{Gaia} DR4 ellipsoidals is available in {\tt vari\_classifier\_result} table \citep{DR4-DPACP-258}. Another, potentially interesting sample was publish within the Gaia DR4 Long Period Variables catalog \citep{DR4-DPACP-254}. 

The spectroscopic follow-up efforts so far has been largely limited by the capabilities of the available instruments and the prohibitive cost of large-scale time-series radial velocity observation. However, the current generation of new, multiobject spectroscopic facilities, i.e., 4MOST \citep{deJong2019} and WEAVE \citep{Jin2024}, is likely to change the scene. For instance, a monitoring campaign of more than 700 ellipsoidal binaries is currently a part of 4MOST survey program \citep{Pawlak2023}. These instruments, togather with even larger planned facilities, e.g., WST \citep{WST2024}, will help us to follow-up \textit{Gaia} candidates and discover compact objects residing is short-period binaries.

The epoch radial velocities available in \textit{Gaia} DR4 provide complementary diagnostics already within the survey itself.
Our selected examples show that these data can identify large
spectroscopic mass functions. The most promising candidates require
a reliable RV orbit and higher resolution spectra to estimate the primary's mass, and limits on secondary light contribution to the systems. The present case studies
identify priorities for such follow-up, rather than establish new compact companions of the studied systems.

Eventually, only the photometric approach of detecting dormant black holes in binary systems can fill the gap between the short- and long-period binaries, a gap which is critical to understand the characteristics of formation and evolution of black-hole binaries.

\begin{acknowledgements}
	This work presents results from the European Space Agency (ESA) space mission {\it Gaia}. {\it Gaia} data are being processed by the {\it Gaia} Data Processing and Analysis Consortium (DPAC). Funding for the DPAC is provided by national institutions, in particular the institutions participating in the {\it Gaia} Multilateral Agreement (MLA). The {\it Gaia} mission website is \url{https://www.cosmos.esa.int/gaia}. The {\it Gaia} archive website is \url{https://archives.esac.esa.int/gaia}. The detailed list of acknowledgements for the {\it Gaia} mission and data processing can be found in \citet{DR4-DPACP-297} and at \url{https://gea.esac.esa.int/archive/documentation/GDR4/Miscellaneous/sec_acknowl}. Instructions for how to acknowledge the use of {\it Gaia} data are given at \url{https://www.cosmos.esa.int/web/gaia-users/credits}.
    
    M.P. acknowledges support of the Royal Physiographic Society in Lund through the Märta and Erik Holmbergs Endowment.

    {\L}.W. and M.W. acknowledge support from the Polish National Science Centre DAINA grant No 2024/52/L/ST9/00210. 
    
    {\L}.W. acknowledges support from the EU's Horizon Europe Research and Innovation programme ACME No 101131928 and MNiSW grant DIR/WK/2018/12.
    
    This research was funded in part by the National Science Centre, Poland, grant SONATA 2023/51/D/ST9/00187.
\end{acknowledgements}

\begin{appendix}
\onecolumn

\section{Database queries}

The following ADQL queries can be used to extract the base, silver, and gold samples defined in this paper, from the \textit{Gaia} data archive.\\

\noindent Base sample:
\begin{verbatim}
select * from gaiadr4.vari_compact_companion
\end{verbatim}

\noindent Silver sample:
\begin{verbatim}
select * from gaiadr4.vari_compact_companion where mod_min_mass_ratio > 1 
\end{verbatim}

\noindent Gold sample:
\begin{verbatim}
select * from gaiadr4.vari_compact_companion where mod_min_mass_ratio_three_sigma > 1 
\end{verbatim}

\end{appendix}
\end{document}